\documentclass[reprint,aps,pre,amsmath,amssymb,superscriptaddress,nofootinbib,showkeys]{revtex4-2}

\usepackage[T1]{fontenc}
\usepackage[utf8]{inputenc}
\usepackage{lmodern}
\usepackage{microtype}
\usepackage{mathtools}
\usepackage{bm}
\usepackage{graphicx}
\usepackage{xcolor}
\usepackage[colorlinks=true,citecolor=blue,linkcolor=blue,urlcolor=blue]{hyperref}

\newcommand{\dd}{\mathrm d}
\newcommand{\ii}{\mathrm i}
\newcommand{\ee}{\mathrm e}
\newcommand{\Tr}{\operatorname{Tr}}
\newcommand{\cT}{\mathcal T}

\newcommand{\calD}{\mathcal D}

\newcommand{\F}{\mathrm F}
\newcommand{\R}{\mathrm R}
\newcommand{\ket}[1]{\left|#1\right\rangle}
\newcommand{\bra}[1]{\left\langle#1\right|}

\begin{document}

\title{Quantum work fluctuations on thermally shifted Keldysh contours: Contact-term cancellation in a driven harmonic oscillator}

\author{Ricardo J. S. Afonso}
\email{ricardo.afonso@ifsc.usp.br}
\affiliation{Instituto de F\'isica de S\~ao Carlos, Universidade de S\~ao Paulo, CP 369, 13560-970, S\~ao Carlos, SP, Brazil}

\author{Diogo O. Soares-Pinto}
\email{dosp@ifsc.usp.br}
\affiliation{Instituto de F\'isica de S\~ao Carlos, Universidade de S\~ao Paulo, CP 369, 13560-970, S\~ao Carlos, SP, Brazil}

\date{\today}

\begin{abstract}
Fluctuation relations connect nonequilibrium work statistics with equilibrium free-energy differences. In quantum mechanics, the operational definition of fluctuating work is sensitive to measurement back action and coherence. We represent the two-point measurement characteristic function on a thermally shifted Schwinger--Keldysh contour with fixed-Hamiltonian counting segments. For a translated harmonic trap we calculate the horizontal action difference at finite counting field and subtract its value at zero field. The subtraction compares two placements of the same driving protocol on a single thermal branch. It yields the integrated-power functional together with explicit corrections involving finite differences of position and velocity. We identify the zero-field action with the single-branch equilibrium-symmetry-breaking term, track its contribution to the reference weight, and recover the exact oscillator work statistics from the complete contour trace. The subtracted action also gives the first two work cumulants directly. In the variance, the imaginary contributions from time ordering and the contact term cancel against the second-order response to the counting field, yielding the exact two-point measurement result in either of two time parameterizations.

\end{abstract}


\maketitle

\section{Introduction}
\label{sec:introduction}

Fluctuation relations provide exact constraints on nonequilibrium transformations and have become central to small-scale thermodynamics. The Jarzynski equality relates the exponential average of work to an equilibrium free-energy difference \cite{jarzynski1997nonequilibrium}, while the Crooks theorem refines this statement into a symmetry between forward and time-reversed work distributions \cite{crooks1999entropy}. Their quantum versions are conceptually more delicate because the work is a process-dependent energy transfer, not a state observable. The standard operational route is the two-point measurement (TPM) protocol, in which projective energy measurements at the beginning and end of a unitary driving process define a random work value \cite{talkner2007fluctuation, campisi2011colloquium, esposito2009nonequilibrium, talkner2016aspects}.

The TPM scheme has a clear operational meaning and is directly connected to interferometric reconstructions of the characteristic function \cite{dorner2013extracting,mazzola2013measuring}, including experimental demonstrations in controlled quantum platforms \cite{batalhao2014experimental}. Nevertheless, it also makes the structural tension of quantum work transparent: the first energy measurement removes initial coherences in the energy basis. More generally, no-go results show that one cannot simultaneously demand a positive probability distribution, linear dependence on the initial state, the correct mean energy change for every state, and agreement with TPM on energy-diagonal states \cite{Acin2017nogotheorem}. This has motivated formulations in terms of characteristic functions, quasiprobabilities, and full-counting-statistics objects, where nonclassical features can appear without forcing work to be an ordinary observable \cite{hofer2016negative}.

A natural language for such generating objects is the Schwinger--Keldysh closed-time-path formalism \cite{stefanucci2013nonequilibrium}. In this language, real-time quantum dynamics is represented on a doubled contour, thermal preparation can be encoded by imaginary-time segments, and equilibrium may be formulated as a symmetry of the Keldysh action \cite{sieberer2015thermodynamic,aron2018non}. Related contour choices have also proved useful for thermodynamically consistent semiclassical expansions and fluctuation relations \cite{cavina2023convenient, cavina2026quantum}. In parallel, path-integral approaches to quantum thermodynamics have shown that work and heat characteristic functions admit trajectory-functional representations, with a controlled classical limit \cite{funo2018path, funo2018heat, pellitteri2026exact}.

The purpose of this paper is to combine these viewpoints. We represent the TPM characteristic function as a path integral on a complex-time Keldysh contour deformed by the counting field. The deformation is not merely a calculational device: it identifies which pieces of the contour action are associated with endpoint measurement operators and which pieces contain the explicit protocol dependence. This allows us to identify the action multiplying the counting field in the reorganized integral and to separate it into an integrated-power-like contribution and a deformation-induced contribution. The former reduces to the usual classical work functional; the latter is best interpreted as a contour-symmetry-breaking term rather than as an independent stochastic work.

Funo and Quan derived the integrated-power path functional \cite{funo2018path}. Cavina et al.\ related contour symmetrization to work statistics and compared their representation with that functional \cite{cavina2023convenient}. Yeo evaluated the thermal generators and the symmetry-breaking action for a moving harmonic trap \cite{yeo2019symmetry}. Here we relate the zero-field single-branch action to the finite-counting-field difference for an isolated driven system, keeping the thermal connectors explicit.

We also use the subtracted action to calculate the mean and variance of work for the translated trap. The reference trace equals unity for every real counting field, while the reference weight on paths depends on the time coordinate used to identify trajectories across contours. In Appendix~\ref{app:subtracted_cumulants}, we compare fixed physical time with centered time and show explicitly how the second variation of the insertion in the former becomes a mixed contribution from the insertion and the reference weight in the latter.

Equations~(7)--(10) of Funo and Quan~\cite{funo2018path} show how the counting-field dependence of the integrated-power functional contributes to the second work moment. In the thermally displaced representation used here, we identify the contact term generated by differentiating the time-ordered correlator and evaluate its cancellation in the variance. We also show how changing the time coordinate transfers the compensating term from the second variation of the insertion to a mixed variation of the insertion and the reference weight. This accounts for the same TPM variance in both parametrizations.

The paper is organized as follows. Section~\ref{sec:tpm} reviews the TPM characteristic function and fixes the operator conventions. Section~\ref{sec:thermal_contour} introduces the symmetrically shifted thermal Keldysh contour and its equilibrium symmetry. Section~\ref{sec:deformed_contour} constructs the contour deformation generated by the TPM counting field. Section~\ref{sec:functional} derives the work-like functional and its decomposition. Section~\ref{sec:oscillator} evaluates the construction for a shifted harmonic oscillator. Section~\ref{sec:classical_limit} derives the classical limit. Technical details are collected in the appendices.

\section{Quantum-work characteristic function}
\label{sec:tpm}

Consider an isolated quantum system driven by an externally prescribed protocol $\lambda_t$ during $0\leq t\leq \tau$. The Hamiltonian is denoted by
\begin{equation}
H_t\equiv H(\lambda_t),
\qquad
U_\lambda(\tau,0)=\cT\exp\left[-\frac{\ii}{\hbar}\int_0^\tau\dd t\,H_t\right].
\label{eq:unitary_def}
\end{equation}
For the forward process the initial state is thermal,
\begin{equation}
\rho_0=\frac{\ee^{-\beta H_0}}{Z_0},
\qquad \text{with}\quad
Z_0=\Tr\,\ee^{-\beta H_0},
\label{eq:rho0}
\end{equation}
where $H_0=H(\lambda_0)$. The TPM work distribution is obtained by measuring $H_0$ at $t=0$, evolving with $U_\lambda$, and measuring $H_\tau=H(\lambda_\tau)$ at the final time. If $H_0\ket{n^0}=E_n^0\ket{n^0}$ and $H_\tau\ket{m^\tau}=E_m^\tau\ket{m^\tau}$, the work value is
\begin{equation}
W_{mn}=E_m^\tau-E_n^0,
\label{eq:tpm_work}
\end{equation}
with probability
\begin{equation}
p_{mn}^{\F}=\frac{\ee^{-\beta E_n^0}}{Z_0}
\left|\bra{m^\tau}U_\lambda(\tau,0)\ket{n^0}\right|^2.
\label{eq:tpm_prob}
\end{equation}
The characteristic function is given by
\begin{equation}
\chi_{\F}(\nu)=\int\dd W\,P_{\F}(W)\ee^{\ii\nu W}
\label{eq:chi_def}
\end{equation}
and it can then be written as the trace
\begin{equation}
\chi_{\F}(\nu)=
\Tr\left[
U_\lambda(\tau,0)\ee^{-\ii\nu H_0}\rho_0
U_\lambda^\dagger(\tau,0)\ee^{+\ii\nu H_\tau}
\right].
\label{eq:chi_trace}
\end{equation}
The deduction can be found in Appendix \ref{app:tpm_derivation}. This form will be our starting point. It is equivalent to the usual Heisenberg-picture expression
\begin{equation}
\chi_{\F}(\nu)=\left\langle\ee^{\ii\nu H_\tau^{\rm H}}\ee^{-\ii\nu H_0}\right\rangle_{\rho_0},
\qquad
H_\tau^{\rm H}=U_\lambda^\dagger H_\tau U_\lambda.
\label{eq:chi_heisenberg}
\end{equation}
The reverse process is generated by the reversed protocol $\tilde\lambda_t=\lambda_{\tau-t}$ and starts from $\rho_\tau=\ee^{-\beta H_\tau}/Z_\tau$. Microscopic reversibility gives the standard characteristic-function symmetry
\begin{equation}
Z_0\chi_{\F}(\nu)=Z_\tau\chi_{\R}(-\nu+\ii\beta),
\label{eq:standard_crooks_chi}
\end{equation}
which is the Fourier-space version of Crooks' theorem and implies the Jarzynski equality by setting $\nu=\ii\beta$ \cite{funo2018path, talkner2007fluctuation}.

Equation~\eqref{eq:chi_trace} contains the essential geometric information. The factors $\ee^{-\ii\nu H_0}$ and $\ee^{+\ii\nu H_\tau}$ can be represented as real-time evolutions over intervals of length $\hbar\nu$ at fixed endpoint Hamiltonians. In the path integral this means that the counting field deforms the closed-time contour. In the ordinary coordinate representation, Eq.~\eqref{eq:chi_trace} takes the form
\begin{align}
\chi_{\F}(\nu)=&
\int\,
\exp\left\{\frac{\ii}{\hbar}
\left(S^-_\nu[x_+;\lambda]-S^-_\nu[x_-;\lambda]\right)\right\}\notag\\
&\times \rho_0(x_+,x_-) \exp\left(\ii\nu W_+^{\nu}[x_+,\lambda]\right),
\label{eq:chi_real}
\end{align}
where $\rho_0(x_+,x_-)$ is the normalized initial density matrix evaluated at the initial coordinates, and the reference actions are
\begin{align}
    S_\nu^-[x_{\pm}]
    =&
    \int_0^{\tau}\dd s\,L(x_{\pm}(s),\dot x_{\pm}(s);\lambda_s)
    \notag\\
    +&\int_{\tau}^{\tau+\hbar\nu}\dd s\,L(x_{\pm}(s),\dot x_{\pm}(s);\lambda_\tau).
\end{align}
and the functional work has the following form
\begin{equation}
W_+^\nu[x_+,\lambda]=\frac1a\int_0^a\dd t\int_0^\tau\dd s\,\dot\lambda_s\partial_\lambda V(x_+(s+t),\lambda_s),
\end{equation}
where $a=\hbar\nu>0$; the integration includes the normalized initial kernel and identifies the final coordinates. Negative real fields follow by complex conjugation. The derivation for this characteristic function can also be found in \cite{funo2018path}. This approach gives a definition for a work functional.

\section{Thermal Keldysh contour and equilibrium symmetry}
\label{sec:thermal_contour}
We now recall the contour structure used in Ref. \cite{yeo2019symmetry,aron2018non}. For definiteness consider a single coordinate $x$ with
\begin{equation}
H(\lambda_t)=\frac{p^2}{2m}+V(x,\lambda_t),
\quad
L(x,\dot x;\lambda_t)=\frac{m}{2}\dot x^2-V(x,\lambda_t).
\label{eq:model_hamiltonian_general}
\end{equation}
The generalization to many degrees of freedom or fields is straightforward.

Thermal preparation may be represented by imaginary-time evolution. We use a symmetrically shifted Keldysh contour in which the two real-time branches lie at
\begin{equation}
z_+(t)=t+\frac{\ii\hbar\beta}{4},
\qquad
z_-(t)=t-\frac{\ii\hbar\beta}{4},
\qquad 0\leq t\leq\tau,
\label{eq:symmetric_branches}
\end{equation}
with vertical connectors at $t=0$ and $t=\tau$. At equilibrium the branch actions are written as
\begin{equation}
S_\pm[x_\pm]=\int_{\gamma_\pm}\dd z\,L\big[x_\pm(z),\partial_z x_\pm(z);\lambda_z\big].
\label{eq:branch_actions}
\end{equation}
When the Hamiltonian is time independent, $\lambda_z=\lambda_0$, the contour action is invariant under the transformation
\begin{equation}
\mathcal K:
\quad
x_\pm(z)\mapsto \widetilde x_\pm(z)
=x_\pm\left(\tau-z\pm\frac{\ii\hbar\beta}{2}\right),
\label{eq:K_transform}
\end{equation}
up to the usual reversal of time-odd variables. Indeed, the horizontal segment is mapped onto itself with $t\mapsto \tau-t$, while the vertical segment at $t=0$ is exchanged with the vertical segment at $t=\tau$. Thus
\begin{equation}
S_\pm[\widetilde x_\pm]=S_\pm[x_\pm]
\qquad\text{for equilibrium dynamics.}
\label{eq:equilibrium_symmetry}
\end{equation}
This is the form of the equilibrium or dynamical-KMS symmetry relevant to the present construction \cite{sieberer2015thermodynamic,aron2018non,yeo2019symmetry}.

When $\lambda_t$ is explicitly time dependent, Eq.~\eqref{eq:K_transform} maps $\lambda_t$ to $\lambda_{\tau-t}$. The action is no longer invariant under the forward protocol. The failure of Eq.~\eqref{eq:equilibrium_symmetry} is controlled by the protocol derivative $\dot\lambda_t$ and is the origin of the work-like functional identified below.

\section{Counting-field deformation of the contour}

\subsection{The actions in the new contour}
\label{sec:deformed_contour}
The path-integral form of Eq.~\eqref{eq:chi_trace} is obtained by inserting coordinate resolutions of the identity on both branches. The counting factors are interpreted as short propagations at fixed endpoint Hamiltonians,
\begin{align}
\ee^{-\ii\nu H_0}&=\exp\left[-\frac{\ii}{\hbar}\int_0^{\hbar\nu}\dd s\,H_0\right],
\label{eq:initial_count_evol}\\
\ee^{+\ii\nu H_\tau}&=\exp\left[+\frac{\ii}{\hbar}\int_\tau^{\tau+\hbar\nu}\dd s\,H_\tau\right].
\label{eq:final_count_evol}
\end{align}
Consequently, the forward and backward branches acquire additional horizontal pieces of length $\hbar\nu$. We denote the resulting contour by $\gamma_\nu^\pm$.

On the driven pieces the shifted resolutions of the identity give the evolution operators
\begin{equation}
{\cal U}_\pm(t,0)=G_\pm(t)U_\lambda(t,0)G_\pm^{-1}(0),
\end{equation}
where $G_\pm(t)=e^{b_\pm H_t}$ and $b_\pm=\pm\beta/4$.
Differentiating this product gives the horizontal generator $H_t+M_\pm(t)$ with
\begin{equation}
M_\pm=\ii\hbar b_\pm\int_0^1\dd r\,
 e^{r b_\pm H_t}\dot H_t e^{-r b_\pm H_t}.
\label{eq:generator}
\end{equation}
It vanishes on the counting segments. We denote the horizontal actions by $S_{2,\nu}^\pm$ and their real-time path arguments by $x_\pm^{\rm h}(s)=x_\pm(s\pm\ii\hbar\beta/4)$. We orient both actions in increasing $s$ and insert their difference in the exponent. For general potentials the time-sliced phase-space kernel uses the ordered symbol of $H_t+M_\pm$ (for example its Weyl symbol with midpoint slicing). The local coordinate Lagrangians below follow by Gaussian momentum integration for the oscillator.

With the thermal vertical segments included symmetrically, the characteristic function becomes
\begin{equation}
\chi_{\F}(\nu)=\frac{1}{Z_0}
\int\,
\exp\left\{\frac{\ii}{\hbar}
\left(S^+_\nu[x_+;\lambda]-S^-_\nu[x_-;\lambda]\right)\right\},
\label{eq:chi_path_integral}
\end{equation}
where endpoint identifications are imposed by the trace and the integral symbol is over $\calD x_+\calD x_-$ factor. A full derivation of Eq. \eqref{eq:chi_path_integral} is found in Appendix \ref{app:full-characteristic-contour}. $S_{\nu}^{\pm}$ are contour actions on $\gamma_\nu^\pm$ and are given by
\begin{equation}
    S_\nu^{\pm} = S_1^{\pm}[x_\pm,\lambda_0]+S^{\pm}_{2,\nu}[x_\pm,\lambda]+S_3^{\pm}[x_\pm,\lambda_\tau]
\end{equation}
with vertical pieces $S_{1,3}^\pm$ inherited from the thermal contour. Let $L_{\pm,s}(\lambda,\ell)$ denote the horizontal action density on the shifted path with protocol value $\lambda$ and rate $\ell$, and $L_s(\lambda)$ the fixed-Hamiltonian density. On a general phase-space path these denote $p\dot x-H-M_\pm^{\rm W}$ and $p\dot x-H$, respectively, where the superscript denotes the Weyl symbol. For the oscillator they also admit the coordinate representation of Appendix~\ref{app:oscillator_kernel}. The two profiles are
\begin{align}
S^+_{2,\nu}[x_+;\lambda]
=&\int_0^a\dd s\,L_s(\lambda_0)
\notag\\
&+\int_a^{\tau+a}\dd s\,L_{+,s}(\lambda_{s-a},\dot\lambda_{s-a}),
\label{eq:Splus_horizontal_schematic}\\
S^-_{2,\nu}[x_-;\lambda]
=&\int_0^\tau\dd s\,L_{-,s}(\lambda_s,\dot\lambda_s)
\notag\\
&+
\int_\tau^{\tau+a}\dd s\,L_s(\lambda_\tau),
\label{eq:Sminus_horizontal_schematic}
\end{align}
where $z=s\pm\ii\hbar\beta/4$, with the understanding that the paths are evaluated on the shifted lines $\operatorname{Im}z=\pm\hbar\beta/4$. The vertical pieces carry the thermal factors and a detailed derivation is given in Appendix~\ref{app:contour_derivation}.

The important point is conceptual. The additional interval of duration $\hbar\nu$ is not a driven interval: it is generated by fixed endpoint Hamiltonians. Thus, not every piece of the counting-field dependence should be interpreted as fluctuating work along a trajectory. To identify the protocol-dependent part, one must reorganize the contour action so that terms proportional to $\dot\lambda_t$ are isolated.

\begin{figure}[h]
    \centering
    \includegraphics[width=0.9\linewidth]{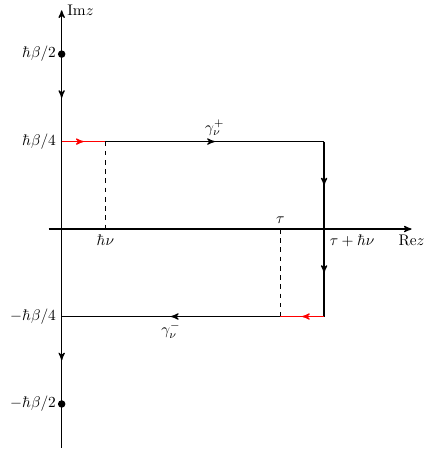}
\caption{Counting contour for $a=\hbar\nu>0$. The upper branch first evolves at $H_0$ for time $a$ and then undergoes the drive. In increasing horizontal coordinate the lower branch undergoes the drive first and then evolves at $H_\tau$. The contour reflection is given by Eq.~\eqref{eq:appC_Knu_map}. Arrows give the direction of traversal in the trace.}
    \label{fig:deformed_contour}
\end{figure}
In Fig. \ref{fig:deformed_contour}, we can see that the actions we derived here are given by $\gamma_\nu^{+}$ and $\gamma_\nu^{-}$ with different endpoints.

\subsection{Work-like functional from horizontal action differences}
\label{sec:functional}

We now define the work-like functional entering the counting-field insertion. After the contour reorganization described above, compare the two horizontal actions evaluated on the same upper-branch path and define
\begin{equation}
D_\nu[x_+]\equiv S^+_{2,\nu}[x_+;\lambda]-S^-_{2,\nu}[x_+;\lambda]
\equiv \hbar\nu\,\sigma_+[x_+;\lambda].
\label{eq:sigma_definition}
\end{equation}
The lower-branch functional $\sigma_-$ is defined analogously. Since the left-hand side has dimensions of action, $\sigma_+$ has dimensions of energy.

Write $B_\pm(s,u)=L_{\pm,s}(\lambda_u,\dot\lambda_u)-L_s(\lambda_u)$ for the thermal correction on the common path. For a general potential the phase-space form has $B_\pm=-M_\pm^{\rm W}$; for the coordinate oscillator kernel $B_\pm$ is obtained after momentum integration. Differentiating the horizontal actions with respect to the partial protocol duration gives exactly
\begin{align}
a\sigma_+={}&aW_+^\nu+\int_0^\tau\dd u\,[B_+(u+a,u)-B_-(u,u)].
\label{eq:sigma_explicit}
\end{align}
In particular the leading thermal term in a formal expansion of the generator is $M_\pm=\pm\ii\hbar\beta\dot H_t/4+\cdots$. The corresponding action correction has the opposite sign. Appendix~\ref{app:full-characteristic-contour} displays the resulting potential derivatives explicitly.
Here $x_+^h(s)\equiv x_+(s+\ii\hbar\beta/4)$. We separate $\sigma_+$ into two contributions,
\begin{equation}
\sigma_+=\sigma_+^{\rm K}+W_+^\nu,
\label{eq:sigma_split}
\end{equation}
where the first term is the thermal-contour or KMS-breaking contribution and the second is the supplied-power-like contribution,
\begin{equation}
W_+^\nu[x_+;\lambda]
=\frac{1}{\hbar\nu}\int_0^\tau\dd u\int_u^{u+\hbar\nu}\dd s\,
\dot\lambda_u\partial_{\lambda_u}
V(x^{\text{h}}_+(s),\lambda_u).
\label{eq:Wnu_definition}
\end{equation}
 The terminology is deliberate. The term $W_+^\nu$ is the part with the same structure as the integrated power and has a direct classical limit. The term $\sigma_+^{\rm K}$ is not an independent stochastic work; it comes from the thermal displacement of the contour and is responsible for the way the equilibrium contour symmetry is modified by the counting deformation.

Taking the regular small-counting-field limit of Eq.~\eqref{eq:Wnu_definition},
\begin{equation}
W_+=\lim_{\nu\to0}W_+^\nu[x_+;\lambda]
=\int_0^\tau\dd u\,\dot\lambda_u\partial_{\lambda_u}
V(x_+^{\text{h}}(u),\lambda_u).
\label{eq:Wplus_limit}
\end{equation}
This is the contour analogue of the classical supplied work. If $\dot\lambda_u=0$, then both $W_+^\nu$ and $\sigma_+^{\rm K}$ vanish, as expected for a protocol with no external driving.

The characteristic function can now be written in the form
\begin{equation}
\chi_{\F}(\nu)=\frac{1}{Z_0}
\int\calD x_+\calD x_-\,
\ee^{\frac{\ii}{\hbar}S_{\rm red}[x_+,x_-;\lambda]}
\ee^{\ii\nu\sigma_+[x_+;\lambda]},
\label{eq:chi_sigma_form}
\end{equation}
Here $S_{\rm red}$ contains the vertical actions and the common lower horizontal reference action [Eq.~\eqref{eq:appC_Sred}]. Equation~\eqref{eq:chi_sigma_form} identifies an insertion in the contour representation. Both the reference action and the domain depend on $\nu$, so extracting cumulants requires differentiating the full integral. Define $\bar\chi_{\F,\R}(\nu)=\chi_{\F,\R}(\nu+\ii\beta/2)$. In this centered convention Eq.~\eqref{eq:standard_crooks_chi} becomes
\begin{equation}
    \bar\chi_{\F}(\nu)Z_0 = \bar\chi_{\R}(-\nu)Z_{\tau}.
\end{equation}

Here $x$ is the same parametrized horizontal path in both functionals; in the integral it is $x_+^{\rm h}$. Define $D_0$ on its restriction to $[0,\tau]$. Let $S_{2,\nu}^{+,{\rm ref}}$ use the upper generator with the lower timing of the drive. The fixed segments have $M_\pm=0$, so that $S_{2,\nu}^{+,{\rm ref}}-S_{2,\nu}^-=D_0$ on the same path. Hence
\begin{equation}
D_\nu-D_0=S_{2,\nu}^+-S_{2,\nu}^{+,{\rm ref}} .
\label{eq:sub}
\end{equation}
Accordingly the reference action becomes $S_{\rm red}+D_0$ when the extracted insertion is $\exp[\ii(D_\nu-D_0)/\hbar]$.

\section{Example: shifted harmonic oscillator}
\label{sec:oscillator}

We illustrate the construction with a harmonic oscillator whose center is driven by the protocol $\lambda_t$,
\begin{equation}
H_t=\frac{p^2}{2m}+\frac{m\omega^2}{2}(x-\lambda_t)^2.
\label{eq:shifted_oscillator}
\end{equation}
The generalized force is
\begin{equation}
\partial_\lambda H_t=-m\omega^2(x-\lambda_t),
\label{eq:generalized_force_osc}
\end{equation}
so the classical work performed on the oscillator is
\begin{equation}
W_{\rm cl}=-m\omega^2\int_0^\tau\dd t\,\dot\lambda_t\,[x_{\rm cl}(t)-\lambda_t].
\label{eq:oscillator_classical_work}
\end{equation}

The contour deformation introduces the operator
\begin{equation}
M_+(t)=\frac{\ii\hbar\beta}{4}
\int_0^1\dd \xi\,
\ee^{\xi\beta H_t/4}\dot H_t\ee^{-\xi\beta H_t/4}.
\label{eq:Mplus_def}
\end{equation}
Writing $y=x-\lambda_t$ and using the harmonic-oscillator identity
\begin{equation}
\ee^{-bH_t}y\ee^{bH_t}=y\cosh(\hbar\omega b)+\frac{\ii p}{m\omega}\sinh(\hbar\omega b),
\label{eq:ho_identity}
\end{equation}
and setting $\alpha=\beta\hbar\omega/4$, one obtains
\begin{equation}
M_+(t)=
-\ii m\omega\dot\lambda_t(x-\lambda_t)\sinh\alpha
-\dot\lambda_t p\,[\cosh\alpha-1].
\label{eq:Mplus_result}
\end{equation}
The short-time kernel remains Gaussian, so the deformed action can be evaluated explicitly. The part of the functional with supplied-power structure is
\begin{equation}
W_+^\nu[x_+;\lambda]=
-\frac{m\omega^2}{\hbar\nu}
\int_0^\tau\dd u\int_u^{u+\hbar\nu}\dd s\,
\dot\lambda_u\,[x_+^{\text{h}}(s)-\lambda_u].
\label{eq:osc_Wnu}
\end{equation}
Thus
\begin{equation}
W_+[x_+;\lambda]
=-m\omega^2\int_0^\tau\dd u\,\dot\lambda_u
\big[x_+^{\text{h}}(u)-\lambda_u\big].
\label{eq:osc_Wplus_limit}
\end{equation}
This is the shifted-oscillator version of Eq.~\eqref{eq:Wplus_limit}. For the deformation-induced part, with $c=\cosh\alpha-1$, $s_\alpha=\sinh\alpha$, and $x=x_+^h$, we obtain
\begin{align}
a\sigma_+^{\rm K}
={}&mc\int_0^\tau\dd u\,\dot\lambda_u[\dot x(u+a)-\dot x(u)]\nonumber\\
&+\ii m\omega s_\alpha\int_0^\tau\dd u\,\dot\lambda_u
[x(u+a)+x(u)-2\lambda_u].
\label{eq:osc_sigmaK}
\end{align}
Equations~\eqref{eq:osc_Wnu} and \eqref{eq:osc_sigmaK} show explicitly the separation between the integrated generalized force and the contour-deformation contribution. Details of the short-time kernel are given in Appendix~\ref{app:oscillator_kernel}.

Using $\delta_a x(u)=x(u+a)-x(u)$, their finite-field action difference is
\begin{align}
D_\nu-D_0={}&aW_+^\nu[x;\lambda]+mc\int_0^\tau\dd u\,\dot\lambda_u\,\delta_a\dot x(u)
\nonumber\\
&+\ii m\omega s_\alpha\int_0^\tau\dd u\,\dot\lambda_u\,\delta_a x(u),
\label{eq:main}\\
D_0={}&2\ii m\omega s_\alpha\int_0^\tau\dd u\,\dot\lambda_u[x(u)-\lambda_u].
\label{eq:zero}
\end{align}
The first term of Eq.~\eqref{eq:main} uses Eq.~\eqref{eq:Wnu_definition} with $\partial_\lambda V=-m\omega^2[x(s)-\lambda_u]$. In particular $D_0=-\Sigma_+$ with the sign convention of Eq.~(72) of Ref.~\cite{yeo2019symmetry}. Appendix~\ref{app:oscillator_kernel} derives each term and evaluates the complete trace.

\subsection{Work cumulants from the subtracted action}
\label{sec:oscillator_cumulants}

Let $\kappa_1$ and $\kappa_2$ denote the mean and variance of TPM work, and let
$F_\omega=\int_0^\tau\dd t\,\dot\lambda_t e^{\ii\omega t}$. Differentiation of the insertion $\exp[\ii(D_\nu-D_0)/\hbar]$ and evaluation of the resulting contour averages give
\begin{align}
\kappa_1&=\frac{m\omega^2}{2}|F_\omega|^2,\nonumber\\
\kappa_2&=\hbar\omega\coth(\beta\hbar\omega/2)\,\kappa_1 .
\label{eq:osc_tpm_cumulants}
\end{align}
These values coincide with the known work statistics of the forced oscillator~\cite{talkner2008statistics,funo2018path}. Their derivation from the subtracted action makes explicit how the contact term enters the second cumulant. In fixed physical time, write $D_\nu-D_0=aA+a^2B/2+O(a^3)$, with $a=\hbar\nu$. The variance is the sum
$\langle A^2\rangle_{{\rm ref},c}-\ii\hbar\langle B\rangle_{\rm ref}$, where the connected average is taken in the normalized reference contour. The imaginary parts from time ordering and from the contact term in $\langle A^2\rangle_{{\rm ref},c}$ are canceled by $-\ii\hbar\langle B\rangle_{\rm ref}$. In centered time, the subtracted action at fixed path has no term quadratic in $a$. The mixed derivative of the reference weight and the first-order insertion then supplies the same correction. Appendix~\ref{app:subtracted_cumulants} evaluates each term explicitly.

\section{Classical limit}
\label{sec:classical_limit}

The classical limit follows by performing the Keldysh rotation
\begin{align}
x_+(t+\ii\hbar\beta/4)&=X(t)+\frac{\xi(t)}{2},\\
x_-(t-\ii\hbar\beta/4)&=X(t)-\frac{\xi(t)}{2}.
\label{eq:keldysh_rotation_classical}
\end{align}

To take the classical limit of the normalized trace we first recombine the thermal factors as in Appendix~\ref{app:full-characteristic-contour}. The same rotation then applies to the ordinary real-time paths in Eq.~\eqref{eq:chi_real}.
For Hamiltonians of the form~\eqref{eq:model_hamiltonian_general}, expansion to first order in the quantum field $\xi$ gives
\begin{align}
S[x_+]-S[x_-]
=&-\int_0^\tau\dd t\,\xi(t)
\left[m\ddot X(t)+\partial_XV(X(t),\lambda_t)\right]
\nonumber\\
&+m[\xi(t)\dot X(t)]_0^\tau+O(\xi^3),
\label{eq:action_linear_xi}
\end{align}
At nonzero $a$ the boundary term at $\tau$ combines with the initial boundary term of the final common $H_\tau$ segment, with momentum matched at the join. The trace sets $\xi(\tau+a)=0$. The initial boundary term gives the Fourier kernel of the initial Wigner transform. Therefore integration over the difference field imposes, at leading semiclassical order,
\begin{equation}
m\ddot X(t)+\partial_XV(X(t),\lambda_t)=0.
\label{eq:classical_eom}
\end{equation}
The initial density matrix becomes, through its Wigner transform, the classical Gibbs distribution in the limit $\hbar\to0$,
\begin{equation}
\rho_{\rm cl}(q_0,p_0)=\frac{\ee^{-\beta H(q_0,p_0;\lambda_0)}}{Z_{\rm cl}}.
\label{eq:classical_gibbs}
\end{equation}

Here $Z_{\rm cl}=\int\dd q\,\dd p\,e^{-\beta H(q,p;\lambda_0)}$ for the measure in Eq.~\eqref{eq:classical_chi}.
The supplied-power part of the functional becomes
\begin{equation}
W_+\longrightarrow W_{\rm cl}[X,P]
=\int_0^\tau\dd t\,\dot\lambda_t\partial_{\lambda_t}H(X(t),P(t);\lambda_t),
\label{eq:classical_work_general}
\end{equation}
where $(X(t),P(t))$ is the classical trajectory generated by the protocol from the initial point $(q_0,p_0)$. Hence the characteristic function reduces to
\begin{equation}
\chi_{\rm cl}(\nu)=
\int\dd q_0\dd p_0\,
\rho_{\rm cl}(q_0,p_0)
\exp\left[\ii\nu W_{\rm cl}[q_0,p_0;\lambda]\right].
\label{eq:classical_chi}
\end{equation}
This is the standard classical characteristic function of work. Since Hamiltonian evolution preserves phase-space volume, Eq.~\eqref{eq:classical_chi} implies the usual classical Jarzynski and Crooks relations \cite{goldstein2002safko,jarzynski2015quantumclassical}.

For the shifted oscillator, Eq.~\eqref{eq:classical_work_general} gives Eq.~\eqref{eq:oscillator_classical_work}. Because the oscillator action is quadratic, the stationary-phase reduction is dynamically exact; quantum corrections enter through the initial Wigner function and through the finite-$\hbar$ structure of the contour deformation.

\section{Discussion and conclusion}
\label{sec:conclusion}

We have formulated the TPM characteristic function of quantum work as a path integral on a counting-field-deformed Keldysh contour. The construction emphasizes a point that is obscured in compact operator expressions: the counting field changes the geometry of the contour, and not all the resulting terms have the same thermodynamic interpretation. The endpoint measurement operators generate fixed-Hamiltonian contour pieces, while the physical driving appears through the explicit $\dot\lambda_t$ dependence of the horizontal action.

The functional obtained from the horizontal action differences is naturally divided into two parts. The first is a power-like functional supported on the driven interval. In the limit of small counting-field deformation it becomes the contour version of $\int\dot\lambda\partial_\lambda H$, and in the classical limit it reduces to the standard classical work. The second part is induced by the thermal vertical structure of the contour and keeps track of how the equilibrium contour symmetry is modified. This term is essential for the contour identity, but should not be interpreted as an independent classical work random variable.

The shifted harmonic oscillator shows that the formal construction can be explicitly evaluated. The deformation kernel is computable in closed form, the short-time propagator remains Gaussian, and the work-like part collapses to the expected integrated force. 

The zero-field subtraction makes the connection with Yeo quantitative. The full action difference retains a thermal contribution even at zero counting field. Subtracting it at fixed path compares two placements of the same driven upper generator. The remaining velocity and position differences enter the full trace together with the reference weight, as demonstrated explicitly for the oscillator below.

The present analysis is restricted to thermally isolated dynamics. A natural next step is to combine the same contour-deformation strategy with Feynman--Vernon--influence functionals, where heat rather than work becomes the most natural counted quantity. In that setting, the relevant question is whether the influence functional preserves, modifies, or breaks the thermal contour symmetry. The closed-system construction developed here provides the benchmark against which such open-system generalizations can be compared.

For the translated trap, the subtracted action yields the mean work $\kappa_1$ and variance $\kappa_2=\hbar\omega\coth(\beta\hbar\omega/2)\,\kappa_1$ [Eqs.~\eqref{eq:cum_mean} and \eqref{eq:cum_variance}]. The imaginary part of the ordered two-point function, including its contact contribution after differentiation, cancels against the second variation of the insertion in fixed physical time. In centered time the mixed term with the reference weight supplies the same cancellation. This calculation identifies the contributions that must be combined to recover the real TPM variance from the contour action.

\section*{Acknowledgments}
DOSP acknowledge financial support from Brazilian funding agencies CNPq (Grant No. 305766/2026-0). This work was supported by the Coordenação de perfeiçoamento de Pessoal de Nível Superior (CAPES), Brazil (Finance
Code 001). OpenAI’s ChatGPT (GPT-6.2) was used to assist with drafting and revising portions of the manuscript, exploring and checking intermediate mathematical arguments. The authors directed its use through task-specific prompts and independently verified all mathematical statements and manuscript text. All scientific decisions and conclusions were made by the authors, who take full responsibility for the content of this work.

\bibliographystyle{apsrev4-2}
\bibliography{Reference}
\onecolumngrid
\appendix

\section{Derivation of the TPM trace formula}
\label{app:tpm_derivation}
Here we show a derivation for the characteristic function Eq. \eqref{eq:chi_trace}. At time $t=0$ and $t=\tau$ we do a projective measurement onto the Hamiltonian
\begin{equation}
H_0=\sum_nE_n^0\Pi_n^0,
\qquad
H_\tau=\sum_mE_m^\tau\Pi_m^\tau.
\end{equation}
For an initial state diagonal in the eigenbasis of $H_0$, the TPM distribution is
\begin{equation}
P_{\F}(W)=\sum_{m,n}\Tr\left[
\Pi_m^\tau U_\lambda\Pi_n^0\rho_0\Pi_n^0U_\lambda^\dagger\Pi_m^\tau
\right]
\delta(W-E_m^\tau+E_n^0).
\end{equation}
The characteristic function is therefore
\begin{align}
\chi_{\F}(\nu)
&=\sum_{m,n}\ee^{\ii\nu(E_m^\tau-E_n^0)}
\Tr\left[
\Pi_m^\tau U_\lambda\Pi_n^0\rho_0\Pi_n^0U_\lambda^\dagger\Pi_m^\tau
\right]
\nonumber\\
&=\Tr\left[
U_\lambda\ee^{-\ii\nu H_0}\rho_0U_\lambda^\dagger\ee^{+\ii\nu H_\tau}
\right],
\end{align}
which is Eq.~\eqref{eq:chi_trace}. Further similar derivation can be found in references \cite{talkner2007fluctuation, hanggi2008finite}

\section{Contour representation of the characteristic function}
\label{app:contour_derivation}

Consider the matrix element
\begin{equation}
\bra{x_f}U_\lambda(\tau,0)\ee^{-\ii\nu H_0}\ket{x_i}.
\end{equation}
The factor $\ee^{-\ii\nu H_0}$ is a propagator of duration $\hbar\nu$ generated by the initial Hamiltonian. Thus
\begin{equation}
\bra{x_f}U_\lambda\ee^{-\ii\nu H_0}\ket{x_i}
=
\int_{x_i}^{x_f}\calD x_+\,
\exp\left[\frac{\ii}{\hbar}S_1^\nu[x_+]\right],
\end{equation}
with
\begin{equation}
S_1^\nu[x_+]
=
\int_0^{\hbar\nu}\dd s\,L(x_+(s),\dot x_+(s);\lambda_0)
+
\int_{\hbar\nu}^{\tau+\hbar\nu}\dd s\,L(x_+(s),\dot x_+(s);\lambda_{s-\hbar\nu}).
\end{equation}
Similarly,
\begin{equation}
\bra{x_i'}U_\lambda^\dagger\ee^{+\ii\nu H_\tau}\ket{x_f'}
=
\int_{x_i'}^{x_f'}\calD x_-\,
\exp\left[-\frac{\ii}{\hbar}S_2^\nu[x_-]\right],
\end{equation}
where
\begin{equation}
S_2^\nu[x_-]
=
\int_0^{\tau}\dd s\,L(x_-(s),\dot x_-(s);\lambda_s)
+
\int_{\tau}^{\tau+\hbar\nu}\dd s\,L(x_-(s),\dot x_-(s);\lambda_\tau).
\end{equation}
Inserting the kernels and the normalized initial density matrix in Eq.~\eqref{eq:chi_trace} gives the ordinary contour of Eq.~\eqref{eq:chi_real}. The thermally shifted representation in Eq.~\eqref{eq:chi_path_integral} additionally requires the transformations derived in the next appendix.

\section{Full contour derivation of the characteristic function}
\label{app:full-characteristic-contour}

In this appendix we derive the contour representation of the
characteristic function used in the main text and show how the
horizontal action difference leads to the functional
$\sigma_+[x_+;\lambda]$.  The purpose is to make explicit the
role of the counting-field deformation in the complex-time
Keldysh contour.

We start from the TPM characteristic function
\begin{equation}
    \chi_F(\nu)
    =
    \Tr\!\left[
        U_\lambda(\tau,0)e^{-i\nu H_0}\rho_0
        U_\lambda^\dagger(\tau,0)e^{+i\nu H_\tau}
    \right],
    \label{eq:appC_trace_chi}
\end{equation}
where
\begin{equation}
    H_0 \equiv H(\lambda_0),
    \qquad
    H_\tau \equiv H(\lambda_\tau),
    \qquad
    \rho_0 = \frac{e^{-\beta H_0}}{Z_0}.
\end{equation}
The counting factors may be interpreted as short real-time
propagations at fixed endpoint Hamiltonians,
\begin{equation}
    e^{-i\nu H_0}
    =
    \exp\!\left[
        -\frac{i}{\hbar}\int_0^{\hbar\nu} ds\, H_0
    \right],
    \qquad
    e^{+i\nu H_\tau}
    =
    \exp\!\left[
        +\frac{i}{\hbar}\int_\tau^{\tau+\hbar\nu} ds\, H_\tau
    \right].
    \label{eq:appC_counting_as_propagation}
\end{equation}
Thus the counting field does not enter as a local observable
inserted at an instant.  Rather, it changes the contour itself
by adding horizontal pieces of length $\hbar\nu$.

To implement the thermal Keldysh contour we insert, on each
branch, the deformed resolution of the identity
\begin{equation}
    \mathbb{I}_a(s)
    =
    \int dx_a\,
    e^{+\frac{i}{\hbar}\theta_a(s)H(s)}
    |x_a\rangle\langle x_a|
    e^{-\frac{i}{\hbar}\theta_a(s)H(s)},
    \qquad a=\pm,
    \label{eq:appC_deformed_resolution}
\end{equation}
with
\begin{equation}
    \theta_+(s)=+\frac{i\hbar\beta}{4},
    \qquad
    \theta_-(s)=-\frac{i\hbar\beta}{4}.
    \label{eq:appC_theta_pm}
\end{equation}
Equivalently, the two real-time branches are displaced to
\begin{equation}
    z_+(s)=s+\frac{i\hbar\beta}{4},
    \qquad
    z_-(s)=s-\frac{i\hbar\beta}{4}.
\end{equation}
The remaining factors of the thermal density matrix are carried
by the vertical pieces of the contour.

After inserting Eq.~\eqref{eq:appC_deformed_resolution} into
Eq.~\eqref{eq:appC_trace_chi}, one obtains
\begin{align}
    \chi_F(\nu)
    =
    \frac{1}{Z_0}
    \int d\mu\,
    &
    \langle x_f'|
        e^{-\frac{i}{\hbar}\theta_-(\tau)H_\tau}
        e^{+\frac{i}{\hbar}\theta_+(\tau)H_\tau}
    |x_f\rangle
    \nonumber\\
    \times\,
    &
    \langle x_f|
        e^{-\frac{i}{\hbar}\theta_+(\tau)H_\tau}
        U_\lambda(\tau,0)
        e^{+\frac{i}{\hbar}\theta_+(0)H_0}
    |x_1\rangle
    \nonumber\\
    \times\,
    &
    \langle x_1|
        e^{-\frac{i}{\hbar}\theta_+(0)H_0}
        e^{-i\nu H_0}
        e^{+\frac{i}{\hbar}\theta_+(0)H_0}
    |x_i\rangle
    \nonumber\\
    \times\,
    &
    \langle x_i|
        e^{-\frac{i}{\hbar}\theta_+(0)H_0}
        e^{-\beta H_0}
        e^{+\frac{i}{\hbar}\theta_-(0)H_0}
    |x_i'\rangle
    \nonumber\\
    \times\,
    &
    \langle x_i'|
        e^{-\frac{i}{\hbar}\theta_-(0)H_0}
        U_\lambda^\dagger(\tau,0)
        e^{+\frac{i}{\hbar}\theta_-(\tau)H_\tau}
    |x_2\rangle
    \nonumber\\
    \times\,
    &
    \langle x_2|
        e^{-\frac{i}{\hbar}\theta_-(\tau)H_\tau}
        e^{+i\nu H_\tau}
        e^{+\frac{i}{\hbar}\theta_-(\tau)H_\tau}
    |x_f'\rangle .
    \label{eq:appC_full_matrix_product}
\end{align}
Here $d\mu$ denotes the product of all endpoint coordinate
measures.  Since $e^{\mp i\nu H_{0,\tau}}$ commutes with the
corresponding endpoint Hamiltonian, the counting factors are
ordinary propagators along the added horizontal pieces.  Thus
\begin{equation}
    \langle x_1|e^{-i\nu H_0}|x_i\rangle
    =
    \int_{x_i}^{x_1}\mathcal D x_+\,
    \exp\!\left[
        \frac{i}{\hbar}A_0^\nu[x_+]
    \right],
\end{equation}
with
\begin{equation}
    A_0^\nu[x_+]
    =
    \int_0^{\hbar\nu} ds\,
    L\!\left(x_+(s+i\hbar\beta/4),
             \dot x_+(s+i\hbar\beta/4);
             \lambda_0\right),
    \label{eq:appC_A0}
\end{equation}
and similarly for the final endpoint factor generated by
$H_\tau$.

Write $C_0=e^{-\beta H_0/2}$ and $C_\tau=e^{-\beta H_\tau/2}$. Equation~\eqref{eq:appC_full_matrix_product} reads
\begin{equation}
Z_0\chi_{\F}(\nu)=\Tr[C_\tau{\cal U}_+e^{-\ii\nu H_0} C_0{\cal U}_-^{-1}e^{\ii\nu H_\tau}].
\label{eq:complete}
\end{equation}
The backward factor is the inverse of the forward-oriented lower evolution. Differentiating $G_\pm U_\lambda G_\pm^{-1}(0)$ in its final time gives $H_t+\ii\hbar\dot G_\pm G_\pm^{-1}$. The identity $(\partial_t e^A)e^{-A}=\int_0^1dr\,e^{rA}\dot A e^{-rA}$ gives Eq.~\eqref{eq:generator}. Operators at each endpoint commute with its counting exponential. The factors there reduce to
\begin{equation}
G_+^{-1}(0) C_0 G_-(0)=e^{-\beta H_0},\qquad
G_-^{-1}(\tau) C_\tau G_+(\tau)=1 .
\end{equation}
Cyclicity restores Eq.~\eqref{eq:chi_trace} and gives $\chi_{\F}(0)=1$. Retaining the two connectors while using undressed unitary propagation would give $\chi_{\F}(\nu+\ii\beta/2)$.

Combining the counting segment with the physical unitary
evolution, the upper horizontal action is

(In the general phase-space representation the momentum argument and its integration are implicit in the following action notation.)
\begin{equation}
    S^+_{2,\nu}[x_+;\lambda]
    =
    \int_0^{\hbar\nu} ds\,
    L\!\left(x_+^h(s),\dot x_+^h(s);\lambda_0\right)
    +
    \int_{\hbar\nu}^{\tau+\hbar\nu} ds\,
L_+\!\left(x_+^h(s),\dot x_+^h(s);\lambda_{s-\hbar\nu},\dot\lambda_{s-\hbar\nu}\right),
    \label{eq:appC_upper_horizontal_action}
\end{equation}
where we have introduced the shorthand
\begin{equation}
    x_+^h(s) \equiv x_+(s+i\hbar\beta/4).
\end{equation}
The lower horizontal action is
\begin{equation}
    S^-_{2,\nu}[x_-;\lambda]
    =
    \int_0^\tau ds\,
L_-\!\left(x_-^h(s),\dot x_-^h(s);\lambda_s,\dot\lambda_s\right)
    +
    \int_\tau^{\tau+\hbar\nu} ds\,
    L\!\left(x_-^h(s),\dot x_-^h(s);\lambda_\tau\right),
    \label{eq:appC_lower_horizontal_action}
\end{equation}
with
\begin{equation}
    x_-^h(s) \equiv x_-(s-i\hbar\beta/4).
\end{equation}
Together with the vertical thermal pieces,
\begin{equation}
    S^\pm_\nu[x_\pm;\lambda]
    =
    S^\pm_1[x_\pm;\lambda_0]
    +
    S^\pm_{2,\nu}[x_\pm;\lambda]
    +
    S^\pm_3[x_\pm;\lambda_\tau],
    \label{eq:appC_full_branch_action}
\end{equation}
one obtains the path-integral representation
\begin{equation}
    \chi_F(\nu)
    =
    \frac{1}{Z_0}
    \int \mathcal D x_+ \mathcal D x_-\,
    \exp\!\left\{
        \frac{i}{\hbar}
        \left(
            S^+_\nu[x_+;\lambda]
            -
            S^-_\nu[x_-;\lambda]
        \right)
    \right\}.
    \label{eq:appC_chi_path_integral}
\end{equation}
Equation~\eqref{eq:appC_chi_path_integral} is the
contour-deformed representation of the characteristic function.
The counting field appears geometrically: the horizontal
branches have been stretched by the amount $\hbar\nu$.

The contour transformation adapted to the stretched contour is
\begin{equation}
    \mathcal K_\nu:
    \qquad
    x_\pm(z)
    \longmapsto
    \widetilde x_\pm(z)
    =
    x_\pm\!\left(
        \tau+\hbar\nu-z
        \pm
        \frac{i\hbar\beta}{2}
    \right).
    \label{eq:appC_Knu_map}
\end{equation}
For $\nu=0$ this reduces to the equilibrium transformation
used in the main text. For $\nu\neq0$, the map exchanges the
vertical pieces as before, but the horizontal branch is not mapped
back to the same driven segment.  Instead, the transformation
changes where the fixed-endpoint Hamiltonian pieces sit along
the contour.  This is the origin of the action difference from
which the work-like functional is extracted.

After applying the map \eqref{eq:appC_Knu_map}, it is useful
to compare two horizontal actions evaluated on the same
upper-branch path.  We define
\begin{equation}
    \Delta S_+[x_+;\lambda]
    \equiv
S^+_{2,\nu}[x_+;\lambda]-S^-_{2,\nu}[x_+;\lambda],
    \label{eq:appC_deltaS_def}
\end{equation}
and introduce $\sigma_+$ by
\begin{equation}
    \Delta S_+[x_+;\lambda]
    =
    \hbar\nu\,\sigma_+[x_+;\lambda].
    \label{eq:appC_sigma_def}
\end{equation}
This definition is natural because the difference
$\Delta S_+$ has dimensions of action, whereas $\hbar\nu$
has dimensions of time. Thus $\sigma_+$ has dimensions of
energy and appears conjugate to the counting field.

We now compute $\Delta S_+$. It is convenient to introduce a
partial protocol ending at an intermediate time $u\in[0,\tau]$
and to differentiate the horizontal actions with respect to $u$.
For a Hamiltonian
\begin{equation}
    H(\lambda_t)=\frac{p^2}{2m}+V(x,\lambda_t),
    \qquad
    L=\frac{m}{2}\dot x^2 - V(x,\lambda_t),
\end{equation}
set $L_s(\lambda)=m\dot x(s)^2/2-V(x(s),\lambda)$ for the bare coordinate density, or use $p(s)\dot x(s)-H(x(s),p(s);\lambda)$ before momentum integration. For a fixed path, the upper partial action consists of the initial fixed piece plus $\int_0^u dv\, [L_{v+a}(\lambda_v)+B_+(v+a,v)]$. The lower partial action consists of $\int_0^u dv\, [L_v(\lambda_v)+B_-(v,v)]$ followed by $\int_u^{u+a}ds\,L_s(\lambda_u)$. Applying the Leibniz rule on this last interval gives
\begin{align}
\partial_u S^-_{2,\nu}&=L_u(\lambda_u)+B_-(u,u)+L_{u+a}(\lambda_u)-L_u(\lambda_u)
-\int_u^{u+a}ds\,\dot\lambda_u\,\partial_\lambda V(x(s),\lambda_u),\label{eq:appC_dSminus_du}\\
\partial_u S^+_{2,\nu}&=L_{u+a}(\lambda_u)+B_+(u+a,u).\label{eq:appC_dSplus_du}
\end{align}
The common endpoint density cancels. With the sign fixed by the upper-minus-lower action in the exponent, one obtains
\begin{equation}
\partial_u\Delta S_+=B_+(u+a,u)-B_-(u,u)+
\int_u^{u+a}ds\,\dot\lambda_u\,\partial_\lambda V(x(s),\lambda_u).
\label{eq:appC_dDeltaS_du}
\end{equation}
Integrating Eq.~\eqref{eq:appC_dDeltaS_du} from $u=0$ to
$u=\tau$ gives
\begin{equation}
\hbar\nu\sigma_+=\int_0^\tau du\left[B_+(u+a,u)-B_-(u,u)+\int_u^{u+a}ds\,\dot\lambda_u\partial_\lambda V(x(s),\lambda_u)\right].
\label{eq:appC_sigma_full}
\end{equation}
The initial difference vanishes for a partial drive of zero duration, since both profiles then consist of the same fixed segment. This initial condition is distinct from taking $\nu=0$ at a fixed nonzero drive duration.
This is the expression used in the main text. It is useful to separate the two contributions,
\begin{equation}
    \sigma_+[x_+;\lambda]
    =
    \sigma^K_+[x_+;\lambda]
    +
    W^\nu_+[x_+;\lambda],
    \label{eq:appC_sigma_split}
\end{equation}
where
\begin{align}
a\sigma_+^K&=\int_0^\tau du\,[B_+(u+a,u)-B_-(u,u)]\label{eq:appC_sigmaK}\\
&=-\frac{\ii\hbar\beta}{4}\int_0^\tau du\,\dot\lambda_u\,\partial_{\lambda_u}
[V(x(u+a),\lambda_u)+V(x(u),\lambda_u)]+\cdots .\nonumber
\end{align}
The second line keeps the leading thermal-generator term only. In the phase-space representation the omitted terms arise from conjugating $\dot H_t$ by $e^{rb_\pm H_t}$; in coordinate space the momentum integration must also be performed. Appendix~\ref{app:oscillator_kernel} retains these terms for the moving trap.
and
\begin{equation}
    W^\nu_+[x_+;\lambda]
    =
    \frac{1}{\hbar\nu}
    \int_0^\tau du
    \int_u^{u+\hbar\nu} ds\,
    \dot\lambda_u
    \partial_{\lambda_u}
    V\!\left(x_+^h(s),\lambda_u\right).
    \label{eq:appC_Wnu}
\end{equation}
The term $W^\nu_+$ has the structure of an averaged supplied
power along a horizontal strip of width $\hbar\nu$ in the
deformed contour.  In the regular limit $\nu\to0$,
\begin{equation}
    W_+[x_+;\lambda]
    =
    \lim_{\nu\to0} W^\nu_+[x_+;\lambda]
    =
    \int_0^\tau du\,
    \dot\lambda_u
    \partial_{\lambda_u}
    V\!\left(x_+^h(u),\lambda_u\right).
    \label{eq:appC_Wlimit}
\end{equation}
This is the contour analogue of the classical supplied-work
functional.  The contribution $\sigma^K_+$ is instead tied to
the thermal displacement of the contour and should be
interpreted as the deformation-induced symmetry term.

Finally, inserting Eq.~\eqref{eq:appC_sigma_def} into
Eq.~\eqref{eq:appC_chi_path_integral}, the characteristic
function may be reorganized as
\begin{equation}
    \chi_F(\nu)
    =
    \frac{1}{Z_0}
    \int \mathcal D x_+ \mathcal D x_-\,
    \exp\!\left[
        \frac{i}{\hbar}
        S_{\rm red}[x_+,x_-;\lambda]
    \right]
    \exp\!\left[
        i\nu\sigma_+[x_+;\lambda]
    \right],
    \label{eq:appC_chi_sigma_form}
\end{equation}
where
\begin{equation}
    S_{\rm red}[x_+,x_-;\lambda]
    =
    \Delta S_{\uparrow\downarrow}
    +
    S^-_{2,\nu}[x_+;\lambda]
    -
    S^-_{2,\nu}[x_-;\lambda],
    \label{eq:appC_Sred}
\end{equation}
and
\begin{equation}
    \Delta S_{\uparrow\downarrow}
    =
    S^+_1[x_+;\lambda_0]
    -
    S^-_1[x_-;\lambda_0]
    +
    S^+_3[x_+;\lambda_\tau]
    -
    S^-_3[x_-;\lambda_\tau].
    \label{eq:appC_vertical_delta}
\end{equation}
Equation~\eqref{eq:appC_chi_sigma_form} is not a statement
that $\sigma_+$ is an ordinary classical random variable.
Rather, it identifies the contour functional conjugate to the
counting field in the Schwinger--Keldysh representation of
the TPM characteristic function.

\section{Short-time kernel for the shifted oscillator}
\label{app:oscillator_kernel}

For the shifted oscillator, the deformation operator is Eq.~\eqref{eq:Mplus_result}. The forward short-time kernel is
\begin{align}
&\bra{x_{k+1}}\exp\left[-\frac{\ii}{\hbar}\dd t\,(H_t+M_+(t))\right]\ket{x_k}
\nonumber\\
&=\int\frac{\dd p}{2\pi\hbar}
\exp\left\{
\frac{\ii}{\hbar}p(x_{k+1}-x_k)
-\frac{\ii\dd t}{\hbar}\left[\frac{p^2}{2m}+\frac{m\omega^2}{2}(x_k-\lambda_t)^2+M_+(t)\right]
\right\}.
\end{align}
The term in $M_+$ proportional to $p$ shifts the Gaussian momentum integral. Completing the square gives
\begin{align}
&\bra{x_{k+1}}\exp\left[-\frac{\ii}{\hbar}\dd t\,(H_t+M_+(t))\right]\ket{x_k}
\nonumber\\
&=\left(\frac{m}{2\pi\ii\hbar\dd t}\right)^{1/2}
\exp\left[-\frac{\ii\dd t}{\hbar}\frac{m\omega^2}{2}(x_k-\lambda_t)^2\right]
\nonumber\\
&\quad\times
\exp\left[-\frac{\dd t}{\hbar}m\omega\dot\lambda_t(x_k-\lambda_t)\sinh\alpha\right]
\nonumber\\
&\quad\times
\exp\left\{\frac{\ii\dd t}{\hbar}\frac{m}{2}
\left[\frac{x_{k+1}-x_k}{\dd t}+\dot\lambda_t(\cosh\alpha-1)\right]^2\right\}.
\end{align}
with $\alpha = \beta\hbar\omega/4$. This identifies the effective forward-branch Lagrangian used in Sec.~\ref{sec:oscillator}.

\subsection{Thermal generators and finite-field subtraction}
At fixed $t$ put $y=x-\lambda_t$. The commutators $[H_t,y]=-\ii\hbar p/m$ and $[H_t,p]=\ii\hbar m\omega^2 y$ give
\begin{equation}
e^{r b_\pm H_t}y e^{-r b_\pm H_t}=y\cosh(r b_\pm\hbar\omega)
-\frac{\ii p}{m\omega}\sinh(r b_\pm\hbar\omega).
\end{equation}
Since $\dot H_t=-m\omega^2\dot\lambda_t y$, integrating the two terms in Eq.~\eqref{eq:generator} uses $\int_0^1 dr\,\cosh(rz)=\sinh(z)/z$ and $\int_0^1 dr\,\sinh(rz)=(\cosh z-1)/z$. This yields $M_\pm=\mp\ii m\omega s_\alpha\dot\lambda_t y-c\dot\lambda_t p$, recovering Eq.~\eqref{eq:Mplus_result} on the upper branch. In a time slice of width $\dd t$, let $v=(x_{k+1}-x_k)/\dd t$. Completing the square gives
\begin{equation}
p(v+c\dot\lambda_t)-p^2/(2m)=-[p-m(v+c\dot\lambda_t)]^2/(2m)+m(v+c\dot\lambda_t)^2/2 .
\end{equation}
To time-slicing accuracy the forward-oriented kernels are $(m/2\pi\ii\hbar\dd t)^{1/2}\exp[\ii\dd t L_\pm/\hbar]$, with
\begin{equation}
L_\pm(x,v;\lambda,\dot\lambda)=\frac{m}{2}(v+c\dot\lambda)^2-\frac{m\omega^2}{2}(x-\lambda)^2
\ \pm\ii m\omega s_\alpha\dot\lambda(x-\lambda).
\label{eq:Lpm}
\end{equation}
These are the branch Lagrangians of Ref.~\cite{yeo2019symmetry}, expressed with both branch parameters increasing. Define $L_{\pm,s}(\lambda,\ell)=L_\pm(x(s),\dot x(s);\lambda,\ell)$ for one path $x=x_+^{\rm h}$ on $[0,\tau+a]$. The two placements in Fig.~\ref{fig:deformed_contour} give
\begin{align}
S_{2,\nu}^+[x]&=\int_0^a\dd s\,L_{+,s}(\lambda_0,0)
+\int_0^\tau\dd u\,L_{+,u+a}(\lambda_u,\dot\lambda_u),\\
S_{2,\nu}^-[x]&=\int_0^\tau\dd u\,L_{-,u}(\lambda_u,\dot\lambda_u)
+\int_\tau^{\tau+a}\dd s\,L_{-,s}(\lambda_\tau,0).
\end{align}
At $a=0$ the kinetic and potential parts agree, and the imaginary parts give Eq.~\eqref{eq:zero}. Under reversal of the path and protocol both $v$ and $\dot\lambda$ change sign. The squared velocity in Eq.~\eqref{eq:Lpm} is invariant, whereas the imaginary term changes sign. Yeo's reversed-minus-direct upper-branch action equals $-D_0$ with the protocol and path identified as in Eq.~(72) of Ref.~\cite{yeo2019symmetry}. The work-like quantity in Eq.~(73) of that reference combines both paths.

To subtract $D_0$, replace $L_-$ by $L_+$ in the second profile to form $S_{2,\nu}^{+,{\rm ref}}$. The fixed part stays identical and the driven part increases by $D_0$, proving Eq.~\eqref{eq:sub}. Extend $\lambda_s$ by its endpoint values outside $[0,\tau]$, writing $\lambda_{\rm ext}(s)$ for the extension. For a continuous, piecewise smooth protocol the potential part is
\begin{align}
\Delta S_V
&=\int_0^{\tau+a}\dd s\,[V(x(s),\lambda_{\rm ext}(s))-V(x(s),\lambda_{\rm ext}(s-a))]\nonumber\\
&=\int_0^{\tau+a}\dd s\int_{s-a}^s\dd u\,
\dot\lambda_{\rm ext}(u)\partial_\lambda V(x(s),\lambda_{\rm ext}(u))\nonumber\\
&=-m\omega^2\int_0^\tau\dd u\,\dot\lambda_u\int_u^{u+a}\dd s\,[x(s)-\lambda_u]
=aW_+^\nu[x;\lambda].
\end{align}
Here $\dot\lambda_{\rm ext}$ vanishes outside the drive, and $u\leq s\leq u+a$ after exchanging the integrations. The bare $\dot x^2$ term cancels over the full path, and the two terms proportional to $\dot\lambda_u^2$ integrate to the same number over $[0,\tau]$. The remaining kinetic and imaginary parts are
\begin{align}
\Delta S_{\rm kin}&=mc\int_0^\tau\dd u\,\dot\lambda_u[\dot x(u+a)-\dot x(u)],\\
\Delta S_{\rm im}&=\ii m\omega s_\alpha\int_0^\tau\dd u\,\dot\lambda_u
\{[x(u+a)-\lambda_u]-[x(u)-\lambda_u]\}.
\end{align}
Their sum with $\Delta S_V$ is Eq.~\eqref{eq:main}. In the split $\sigma_+=W_+^\nu+\sigma_+^K$ one has $a\sigma_+^K=D_0+\Delta S_{\rm kin}+\Delta S_{\rm im}$. The action $D_\nu$ is regular even when $\sigma_+$ has a pole at zero field. For a twice continuously differentiable drive, summation by parts in the sliced action yields
\begin{equation}
\Delta S_{\rm kin}=mc[\dot\lambda_u\,\delta_a x(u)]_0^\tau
-mc\int_0^\tau\dd u\,\ddot\lambda_u\,\delta_a x(u).
\end{equation}
The endpoint term vanishes for a drive starting and ending at rest. For smooth test paths the small-field limit is
\begin{equation}
\lim_{\nu\to0^+}\frac{D_\nu-D_0}{\hbar\nu}
=\int_0^\tau\dd u\,\dot\lambda_u
\left[-m\omega^2(x(u)-\lambda_u)+mc\,\ddot x(u)+\ii m\omega s_\alpha\,\dot x(u)\right].
\end{equation}
This follows from $\delta_a x/a\to\dot x$, $\delta_a\dot x/a\to\ddot x$, and the limit of the average of $x(s)$ over $[u,u+a]$. At fixed $\beta$, $c=O(\hbar^2)$ and $s_\alpha=O(\hbar)$; on a classical trajectory the remaining term is the supplied work. Moments at finite $\hbar$ require differentiation of the complete trace, including its reference weight.

\subsection{Exact check of the complete contour trace}
After the endpoint cancellations in Eq.~\eqref{eq:complete}, transform to the frame translating with the trap, using $T(\lambda)=e^{-\ii\lambda p/\hbar}$. In this frame the Hamiltonian is $H_{\rm osc}-\dot\lambda_t p$, and both measurements refer to $H_{\rm osc}=\varepsilon(\hat n+1/2)$, $\varepsilon=\hbar\omega$. In the interaction picture the drive is linear in the ladder operators and its unequal-time commutator is a scalar. Time ordering therefore contributes only a scalar phase multiplying the displacement $\mathcal D(z)=\exp(z\hat a^\dagger-z^*\hat a)$, where
\begin{equation}
z=-\sqrt{\frac{m\omega}{2\hbar}}\int_0^\tau\dd u\,\dot\lambda_u e^{\ii\omega u}.
\end{equation}
The phase and free rotations cancel in the energy trace. With $\theta=\nu\varepsilon$ and $q=|z|^2$ the remaining product is $\mathcal D(-z)\mathcal D(ze^{\ii\theta})$. Its Weyl phase is $\exp(\ii q\sin\theta)$ and the thermal average of the resulting single displacement is $\exp[-q(1-\cos\theta)\coth(\beta\varepsilon/2)]$. Consequently
\begin{equation}
\log\chi_{\F}(\nu)=q\left[\ii\sin(\nu\varepsilon)
+(\cos(\nu\varepsilon)-1)\coth(\beta\varepsilon/2)\right].
\end{equation}
This recovers the known oscillator result \cite{talkner2008statistics,funo2018path}. Both $\chi_{\F}(0)$ and $\chi_{\F}(\ii\beta)$ equal one, as expected for a translation with $\Delta F=0$. Protocol reversal leaves $q$ invariant and the expression obeys Eq.~\eqref{eq:standard_crooks_chi}. At fixed $E_{\rm exc}=q\varepsilon$ the classical limit is $\log\chi_{\rm cl}=\ii\nu E_{\rm exc}-\nu^2E_{\rm exc}/\beta$.

\subsection{Mean and variance from the subtracted action}
\label{app:subtracted_cumulants}

The first two work cumulants can also be obtained from the insertion of $D_\nu-D_0$ itself. Let $f(t)=\dot\lambda_t$, $k=m\omega^2$, and $\Delta_a[x]=D_\nu[x]-D_0[x]$ with $a=\hbar\nu$. For the derivation take $f$ smooth and supported in the interior of $(0,\tau)$. This permits differentiation of the translated kernels as distributions and eliminates endpoint terms in the integrations by parts below. The final cumulants extend by continuity to finite-duration drives approximated by such protocols in $L^1$.

\paragraph{Normalization and fixed physical time.}
After $D_0$ is absorbed into $S_{\rm red}$, the reference assigns the lower timing of the drive to both branches, using the upper generator on the upper branch. Both counting segments now occur at the final Hamiltonian. In the notation of Eq.~\eqref{eq:complete}, its trace is
\begin{equation}
\chi_{\rm ref}(\nu)=\frac{1}{Z_0}\Tr\!\left[
 C_\tau e^{-\ii\nu H_\tau}\mathcal U_+
 C_0\mathcal U_-^{-1}e^{\ii\nu H_\tau}\right]=1 .
\label{eq:cum_ref}
\end{equation}
Cyclicity and $[C_\tau,H_\tau]=0$ remove the counting factors. The remaining trace is the normalized trace at $\nu=0$. For real $\nu$ near zero we may prolong both reference branches to a common fixed final time using $H_\tau$. Any additional pair of evolutions cancels by the same argument. Thus, with a fixed physical time coordinate, the path expectation $\langle\cdot\rangle_{\rm ref}$ has a fixed reference weight and
\begin{equation}
\chi_{\F}(\nu)=\left\langle e^{\ii\Delta_a[x]/\hbar}\right\rangle_{\rm ref},
\qquad x=x_+^h.
\label{eq:cum_insertion}
\end{equation}

To expand Eq.~\eqref{eq:main}, define the differential operator
$P(\partial_t)=-k+mc\,\partial_t^2+\ii m\omega s_\alpha\,\partial_t$.
In the potential part $\int_0^a\dd r\,x(t+r)=ax(t)+a^2\dot x(t)/2+\cdots$. The velocity and coordinate differences are expanded as $\delta_a g=a\dot g+a^2\ddot g/2+\cdots$. This gives
\begin{align}
\Delta_a&=aA+\frac{a^2}{2}B+O(a^3),\nonumber\\
A[x]&=\int_0^\tau\dd t\, f(t)\,[P(\partial_t)x(t)+k\lambda_t],\nonumber\\
B[x]&=\int_0^\tau\dd t\, f(t)P(\partial_t)\dot x(t).
\label{eq:cum_AB}
\end{align}
Derivatives of the path in this expansion are defined by transferring them to $f$ under the integral. Expanding Eq.~\eqref{eq:cum_insertion}, with
$\log\chi_{\F}=\ii\nu\kappa_1-\nu^2\kappa_2/2+o(\nu^2)$, yields
\begin{equation}
\kappa_1=\langle A\rangle_{\rm ref},\qquad
\kappa_2=\langle A^2\rangle_{{\rm ref},c}-\ii\hbar\langle B\rangle_{\rm ref},
\label{eq:cum_fixed}
\end{equation}
where the connected average subtracts $\langle A\rangle_{\rm ref}^2$.

\paragraph{First cumulant.}
Let $X(t)$ be the physical position mean, with
$\ddot X=-\omega^2(X-\lambda_t)$, $X(0)=\lambda_0$, and $\dot X(0)=0$.
The factors $G_+(t)$ on either side of the position insertion convert it to $G_+^{-1}(t)xG_+(t)$ in the physical evolution. Equation~\eqref{eq:ho_identity} therefore gives the upper-branch mean
\begin{equation}
\mu(t)=\langle x(t)\rangle_{\rm ref}
=\lambda_t+(1+c)(X-\lambda_t)+\frac{\ii s_\alpha}{\omega}\dot X .
\label{eq:cum_mu}
\end{equation}
Writing $Y=X-\lambda_t$, one has $\dot\mu=(1+c)\dot X-c f-\ii\omega s_\alpha Y$ and
$\ddot\mu=-(1+c)\omega^2Y-c\dot f-\ii\omega s_\alpha(\dot X-f)$.
In $P\mu$, the imaginary terms cancel and the coefficient of $Y$ reduces to
$-k[(1+c)^2-s_\alpha^2]=-k$. Hence
\begin{equation}
P\mu=-kX-mc^2\dot f,\qquad
\langle A\rangle_{\rm ref}=-k\int_0^\tau\dd t\,f(t)(X-\lambda_t).
\end{equation}
Here $\int f\dot f\,\dd t=[f^2]_0^\tau/2=0$.
Solving the mean equation gives $Y(t)=-\int_0^t\dd u\,f(u)\cos[\omega(t-u)]$ and
$\dot X(t)=\omega\int_0^t\dd u\,f(u)\sin[\omega(t-u)]$. The cosine is symmetric under interchange of its two integration variables, so that
\begin{equation}
\kappa_1=k\int_0^\tau\dd t\int_0^t\dd u\,f(t)f(u)\cos[\omega(t-u)]
=\frac{k}{2}|F_\omega|^2,\qquad F_\omega=\int_0^\tau\dd t\,f(t)e^{\ii\omega t}.
\label{eq:cum_mean}
\end{equation}

\paragraph{Second cumulant and the contact term.}
The linear drive shifts the mean, and the fluctuations evolve with the fixed oscillator frequency. In the physical Heisenberg representation of the dressed fluctuation, the annihilation and creation coefficients are multiplied by $e^\alpha$ and $e^{-\alpha}$, respectively. Those factors cancel in each thermal contraction. With $\bar n=(e^{\beta\hbar\omega}-1)^{-1}$ and $v=t-u$, time ordering on the upper branch gives
\begin{align}
G(v)
&=\langle\mathcal T\,\delta x(t)\delta x(u)\rangle_{\rm ref}\nonumber\\
&=\frac{\hbar}{2m\omega}
\left[(\bar n+1)e^{-\ii\omega|v|}+\bar n e^{\ii\omega|v|}\right]\nonumber\\
&=\frac{\hbar}{2m\omega}\left[
\coth(\beta\hbar\omega/2)\cos(\omega v)-\ii\sin(\omega|v|)\right].
\label{eq:cum_G}
\end{align}
The jump of $G'$ at $v=0$ is $-\ii\hbar/m$. Thus
$(\partial_v^2+\omega^2)G=-(\ii\hbar/m)\delta(v)$ as a distribution.
Transferring derivatives onto this kernel in the connected product of two $A$ insertions gives
\begin{equation}
\langle A^2\rangle_{{\rm ref},c}
=\int_0^\tau\dd t\int_0^\tau\dd u\, f(t)f(u)\,P(\partial_v)P(-\partial_v)G(v).
\end{equation}
The product is bilinear because both insertions are on the upper branch. Using $s_\alpha^2-2c=c^2$,
\begin{align}
P(\partial_v)P(-\partial_v)
&=m^2[(c\partial_v^2-\omega^2)^2+\omega^2s_\alpha^2\partial_v^2]\nonumber\\
&=m^2[\omega^4+c^2\partial_v^2(\partial_v^2+\omega^2)] .
\end{align}
The second term applied to $G$ is $-\ii\hbar mc^2\delta''(v)$. Its integrated contribution is $+\ii\hbar mc^2 K$, since
$\iint f(t)f(u)\delta''(t-u)\,\dd t\,\dd u=\int f\ddot f\,\dd t=-K$.
Introduce
\begin{equation}
J=\int_0^\tau\dd t\int_0^t\dd u\,f(t)f(u)\sin[\omega(t-u)],
\qquad K=\int_0^\tau\dd t\,\dot f^2 .
\end{equation}
The imaginary part of $G$ generates twice the ordered sine integral $J$. Together with its cosine part and the contact term this gives
\begin{equation}
\langle A^2\rangle_{{\rm ref},c}=
\frac{\hbar m\omega^3}{2}\coth(\beta\hbar\omega/2)|F_\omega|^2
+\ii\hbar(-m\omega^3 J+mc^2 K).
\label{eq:cum_AA}
\end{equation}
Taking a time derivative of $P\mu$ and using the expression for $\dot X$ above gives
\begin{equation}
\langle B\rangle_{\rm ref}
=\int_0^\tau\dd t\,f(t)[-k\dot X-mc^2\ddot f]
=-m\omega^3 J+mc^2 K .
\label{eq:cum_B}
\end{equation}
Equation~\eqref{eq:cum_fixed} now cancels both the sine and the contact contributions. The physical variance is
\begin{equation}
\kappa_2=\frac{\hbar m\omega^3}{2}
\coth(\beta\hbar\omega/2)|F_\omega|^2
=\hbar\omega\coth(\beta\hbar\omega/2)\,\kappa_1 .
\label{eq:cum_variance}
\end{equation}
The cancellation precedes any limit of protocols with abrupt start or stop, since $K$ by itself can diverge in such a limit. The two cumulants agree with the complete-trace calculation above, and at fixed $\beta$ the classical limit gives $\kappa_2\to 2\kappa_1/\beta$.

\paragraph{Centered time coordinate and the mixed term.}
To identify paths at different $a$, one may use $y(t)=x(t+a/2)$. The shifted arguments in Eq.~\eqref{eq:main} then appear symmetrically at $t\pm a/2$. The time integral in its potential term is centered over $[-a/2,a/2]$. At fixed $y$ the resulting insertion has expansion $\Delta_a[y]=aA[y]+O(a^3)$, so its explicit second variation vanishes. In this coordinate the normalized reference changes with $a$, with mean $\langle y(t)\rangle_{{\rm ref},a}=\mu(t+a/2)$. Since $A$ is linear,
\begin{equation}
\left.\partial_a\langle A[y]\rangle_{{\rm ref},a}\right|_0
=\frac12\int_0^\tau\dd t\, f(t)P(\partial_t)\dot\mu(t)
=\frac12\langle B\rangle_{\rm ref}.
\end{equation}
Differentiating the product of the weight and the insertion twice produces two mixed contributions. The term involving the second derivative of the weight alone integrates to zero by Eq.~\eqref{eq:cum_ref}. The mixed contribution to the variance is
\begin{equation}
\kappa_{2,{\rm mixed}}=-2\ii\hbar\left.\partial_a\langle A[y]\rangle_{{\rm ref},a}\right|_0
=\ii\hbar m\omega^3J-\ii\hbar mc^2K .
\label{eq:cum_mixed}
\end{equation}
It cancels the imaginary part of Eq.~\eqref{eq:cum_AA}. In fixed physical time the same cancellation is supplied by the explicit second variation of the insertion. The two parametrizations give Eq.~\eqref{eq:cum_variance} with different allocations of the intermediate contributions between the insertion and the reference weight.
\end{document}